\documentclass[letterpaper,twocolumn,10pt]{article}
\usepackage{usenix2019_v3}

\usepackage{booktabs}
\usepackage[utf8]{inputenc}
\usepackage[inline]{enumitem}

\usepackage{glossaries}
\glsdisablehyper

\newacronym{acpi}{ACPI}{Advanced Configuration and Power Interface}
\newacronym{acs}{ACS}{ATA Command Set}
\newacronym{afu}{AFU}{Accelerator Function Unit}
\newacronym{ahci}{AHCI}{Advanced Host Controller Interface}
\newacronym{ascii}{ASCII}{American Standard Code for Information Interchange}
\newacronym{asic}{ASIC}{Application-Specific Integrated Circuit}
\newacronym{ata}{ATA}{AT Attachment}
\newacronym{atapi}{ATAPI}{AT Attachment Packet Interface}
\newacronym{atf}{ATF}{ARM Trusted Firmware}
\newacronym{bar}{BAR}{Base Address Register}
\newacronym{bdk}{BDK}{Board Development Kit}
\newacronym{bist}{BIST}{Built-in Self-test}
\newacronym{bmc}{BMC}{Baseboard Management Controller}
\newacronym{bram}{BRAM}{Block RAM}
\newacronym{caam}{CAAM}{Cryptographic Acceleration and Assurance Module}
\newacronym{cam}{CAM}{Common Access Method}
\newacronym{capi}{CAPI}{Coherent Accelerator Processor Interface}
\newacronym{capp}{CAPP}{Coherent Accelerator Processor Proxy}
\newacronym{cca}{CCA}{Confidential Compute Architecture}
\newacronym{ccip}{CCI-P}{Core Cache Interface}
\newacronym{ccix}{CCIX}{Cache Coherent Interconnect for Accelerators}
\newacronym{ccpi}{CCPI}{Cavium Coherent Processor Interconnect}
\newacronym{ci}{CI}{Continuous Intergration}
\newacronym{clut}{CLUT}{Cache Line Under Test}
\newacronym{cpld}{CPLD}{Complex Programmable Logic Device}
\newacronym{cpu}{CPU}{Central Processing Unit}
\newacronym{cxl}{CXL}{Compute eXpress Link}
\newacronym{dac}{DAC}{Digital Analog Converter}
\newacronym{dc}{DC}{Display Controller}
\newacronym{dep}{DEP}{Data Execution Prevention}
\newacronym{dma}{DMA}{Direct Memory Access}
\newacronym{dos}{DoS}{denial-of-service}
\newacronym{dsl}{DSL}{domain-specific language}
\newacronym{dsp}{DSP}{Digital Signal Processor}
\newacronym{eci}{ECI}{Enzian Coherence Interface}
\newacronym{edma}{eDMA}{Enhanced Direct Memory Access}
\newacronym{ept}{EPT}{Extended Page Table}
\newacronym{esai}{ESAI}{Enhanced Synchronous Audio Interface}
\newacronym{esp}{ESP}{Executable Space Protection}
\newacronym{fat}{FAT}{File Allocation Table}
\newacronym{fis}{FIS}{Frame Information Structure}
\newacronym{fiu}{FUI}{FPGA Interface Unit}
\newacronym{fmc}{FMC}{FPGA Mezzanine Card}
\newacronym{fpga}{FPGA}{Field-Programmable Gate Array}
\newacronym{fsis}{FSIS}{Filesystem Information Sector}
\newacronym{fsm}{FSM}{Finite State Machine}
\newacronym{gpu}{GPU}{Graphics Processing Unit}
\newacronym{gqr}{GQR}{Generalized-Quasi-Reduction}
\newacronym{gsync}{\textsc{GSync}}{Global Synchronization}
\newacronym{hba}{HBA}{Host Bus Adapter}
\newacronym{hbm}{HBM}{High-Bandwidth Memory}
\newacronym{hpc}{HPC}{High-Performance Computing}
\newacronym{i2c}{I\textsuperscript{2}C}{Inter-Integrated Circuit}
\newacronym{ich}{ICH}{I/O Controller Hub}
\newacronym{ic}{IC}{Integrated Circuit}
\newacronym{idc}{IDC}{Inter-Domain Communication}
\newacronym{iee}{IEE}{Inline Encryption Engine}
\newacronym{ipi}{IPI}{Inter-Processor Interrupt}
\newacronym{ip}{IP}{intellectual property block}
\newacronym{ipmi}{IPMI}{Intelligent Platform Management Interface}
\newacronym{iut}{IUT}{Implementation Under Test}
\newacronym{kaslr}{KASLR}{Kernel Address Space Layout Randomization}
\newacronym{lba}{LBA}{Logical Block Address}
\newacronym{llc}{LLC}{Last-Level Cache}
\newacronym{lru}{LRU}{Least-recently used}
\newacronym{mmu}{MMU}{Memory Management Unit}
\newacronym{mpsoc}{MPSoC}{Multiprocessor System-on-a-Chip}
\newacronym{mpu}{MPU}{Memory Protection Unit}
\newacronym{mpx}{MPX}{Memory Protection Extensions}
\newacronym{msi}{MSI}{Message-Signalled Interrupt}
\newacronym{mu}{MU}{Messaging Unit}
\newacronym{ncq}{NCQ}{Native Command Queueing}
\newacronym{nic}{NIC}{Network Interface Adaptor}
\newacronym{numa}{NUMA}{Non-Uniform Memory Access}
\newacronym{nvme}{NVMe}{NVM Express}
\newacronym{ocapi}{OpenCAPI}{Open Coherent Accelerator Processor Interface}
\newacronym{oci}{OCI}{Octeon III multi-node Interconnect}
\newacronym{os}{OS}{Operating System}
\newacronym{pae}{PAE}{Physical Address Extensions}
\newacronym{pata}{PATA}{Parallel ATA}
\newacronym{pcb}{PCB}{Printed Circuit Board}
\newacronym{pcie}{PCIe}{PCI Express}
\newacronym{pci}{PCI}{Peripheral Component Interconnect}
\newacronym{piix}{PIIX}{PCI IDE ISA Xcelerator}
\newacronym{pio}{PIO}{Programmed I/O}
\newacronym{pmbus}{PMBus}{Power Management Bus}
\newacronym{prd}{PRD}{Physical Region Descriptor}
\newacronym{psci}{PSCI}{Power State Coordination Interface}
\newacronym{psl}{PSL}{POWER Service Layer}
\newacronym[longplural={Page Table Entries}]{pte}{PTE}{Page Table Entry}
\newacronym{qpi}{QPI}{QuickPath Interconnect}
\newacronym{rdma}{RDMA}{Remote Direct Memory Access}
\newacronym{rfis}{RFIS}{Received FIS}
\newacronym{rpc}{RPC}{Remote Procedure Call}
\newacronym{rtc}{RTC}{Real Time Clock}
\newacronym{rtl}{RTL}{Register-transfer level}
\newacronym{sai}{SAI}{Synchronous Audio Interface}
\newacronym{sata}{SATA}{Serial ATA}
\newacronym{sbc}{SBC}{single board computer}
\newacronym{scsi}{SCSI}{Small Computer System Interface}
\newacronym{scu}{SCU}{System Controller Unit}
\newacronym{seco}{SECO}{Security Controller}
\newacronym{sgx}{SGX}{Software Guard Extensions}
\newacronym{simd}{SIMD}{Single Input Multiple Data}
\newacronym{sim}{SIM}{SCSI Interface Module}
\newacronym{skb}{SKB}{System Knowledgebase}
\newacronym{smbus}{SMBus}{System Management Bus}
\newacronym{smc}{SMC}{Secure Monitor Call}
\newacronym{smm}{SMM}{System Management Mode}
\newacronym{smmu}{SMMU}{System Memory Management Unit}
\newacronym[longplural={Systems-on-Chip}]{soc}{SoC}{System-on-Chip}
\newacronym[longplural={Systems-on-Module}]{som}{SoM}{System-on-Module}
\newacronym{spl}{SPL}{System Protocol Layer}
\newacronym{tap}{TAP}{Test Access Port}
\newacronym{tcb}{TCB}{Trusted Computing Base}
\newacronym{tcm}{TCM}{Tightly Coupled Memory}
\newacronym{tcp}{TCP}{Transmission Control Protocol}
\newacronym{tdp}{TDP}{Thermal Design Power}
\newacronym{tee}{TEE}{Trusted Execution Environment}
\newacronym{tfa}{TF-A}{Trusted Firmware-A}
\newacronym{tlb}{TLB}{Translation Lookaside Buffer}
\newacronym{tpu}{TPU}{Tensor Processing Unit}
\newacronym{ttbr}{TTBR}{Translation Table Base Register}
\newacronym{uart}{UART}{universal asynchronous receiver-transmitter}
\newacronym{uefi}{UEFI}{Unified Extensible Firmware Interface}
\newacronym{upi}{UPI}{Universal Path Interconnect}
\newacronym{usb}{USB}{Universal Serial BUS}
\newacronym{vfpga}{vFPGA}{Virtual FPGA}
\newacronym{vfs}{VFS}{Virtual Filesystem}
\newacronym{vliw}{VLIW}{Very Long Instruction Word}
\newacronym{vpu}{VPU}{Video Processing Unit}
\newacronym{xmpu}{XMPU}{Xilinx Memory Protection Unit}
\newacronym{xppu}{XPPU}{Xilinx Peripheral Protection Unit}
\newacronym{xrdc}{XRDC}{Extended Resource Domain Controller}

\newacronym{ipc}{IPC}{inter-process communication}

\glsunset{os}
\glsunset{fpga}
\glsunset{pci}
\glsunset{pcie}
\glsunset{usb}

\usepackage{tikz}
\usetikzlibrary{patterns, positioning, shapes, arrows, fit, backgrounds}
\usepackage{pgfplots}

\usepackage{newtxtt}

\usepackage{subcaption}

\usepackage{timeseq}
\usepackage{mkipc}
\usepackage{prioipc}

\usepackage{listings}

\usepackage{array}
\newcommand{\PreserveBackslash}[1]{\let\temp=\\#1\let\\=\temp}
\newcolumntype{R}{>{\PreserveBackslash\raggedleft}p{3cm}}

\usepackage{xspace}
\newcommand{\system}{Gluttony\xspace}
\newcommand{\ipc}{\gls{ipc}\xspace}

\usepackage{comment}

\usepackage{todonotes}

\tikzset{
  cores/.style = {x=1.2cm, y=1.2cm,    % core spacing, task-slot spacing
                  baseline=(current bounding box.north)},  % align tops
  task/.style  = {circle, draw, thick, fill=white, minimum size=8mm, inner sep=0pt},
  ipc/.style   = {-stealth', thick},
}

\newcommand{\drawcores}[2]{%
  \foreach \k in {0,...,#1} {
    \node[font=\bfseries, above] at (\k, 0.05) {core\k};
    \draw (\k, 0) -- (\k, -#2);
  }
  \draw[thick] (-0.35, 0) -- (#1+0.35, 0);
}

\newcommand{\tasknode}[4]{\node[task] (#1) at (#3, -#4-0.5) {#2};}

\begin{document}

\title{\system: Safely Feeding the Hubris Embedded Kernel a Second Core}

 \author{%
     {\rmfamily Roman Meier\thanks{These authors contributed equally to this work.},
      Benedikt Falk\footnotemark[1], Zikai Liu, Timothy Roscoe}\\%
     ETH Zurich\\%
     {\small\texttt{\{roman.meier,zikai.liu,troscoe\}@inf.ethz.ch,
     benedikt.falk@icloud.com}}%
 }

\date{\today}

\maketitle

\begin{abstract}

Single-core embedded microkernels are a common design choice for
critical embedded systems like roots-of-trust: their small footprint,
predictable scheduling, and synchronous, blocking IPC semantics make
them easier to maintain and reason about correctness of their
applications.

However, a single core limits performance.  As vendors
introduce multicore embedded processor variants, the question arises of
how to evolve critical software to multiple cores.
A conventional lock-based kernel might no longer deliver the same
concurrency environment to applications, violating the
assumptions baked into their design.

We present a different approach: evolve an existing,
commercial single-core microkernel with precise IPC behavior --
Hubris -- to a multikernel which preserves its important synchronous IPC
semantics but which can exploit extra cores for performance.
We introduce lightweight \textit{ghost tasks}
which allow true parallelism in the system while
guaranteeing the ordering and communication properties provided
by a single-core system.  We specify the constraints that applications
must satisfy to work in this environment.

Using microbenchmarks and an example IoT networked sensing
application, we show on real hardware that the resulting multikernel
provides the same properties with the desired throughput improvement
over the single-kernel version, incurring modest overhead due to
communications while supporting real-time workloads impossible on a
single core.

\end{abstract}

\section{Introduction}
\label{sec:introduction}

Embedded hardware deployments have grown significantly in complexity over the
last few decades, accompanied by the trend towards multiple cores.
Because they tend to be deployed in static configurations and perform critical
work like industrial control and monitoring, embedded applications have an
especially high requirement for correctness, usually sacrificing performance as trade-off

With the Internet of Things (IoT), computational demands on embedded
applications have increased drastically, requiring full networking
stacks to connect securely to standard IP networks and the internet.

Traditionally, increases in computational power were achieved with more
powerful single-core processors, primarily due to the inherent tension between
exploiting multi-core performance and correctness.  However, multiple smaller
cores instead of fewer larger cores are not only cheaper, but can also meet
tighter energy budgets at equivalent performance.

Popular embedded OSes like Tock~\cite{Levy:Tock:2017},
FreeRTOS~\cite{barry_freertos_2024},
Zephyr~\cite{trinkenreich_zephyr_2026}, and
ThreadX~\cite{lamie_threadx_2009} were all written for single-core
systems first, with multicore support added later.  Aside from
Tock~\cite{Huang:MulticoreTock:2025} all extended their design
to a traditional lock-based SMP kernel model instance which manages all cores.

This is an opportunity for a principled OS design: the
requirements of today's embedded environments -- symmetric and
asymmetric processing on multiple cores with fault and
protection domain isolation, fit well with a multikernel design,
where a separate kernel manages each core.  Given a suitable \gls{ipc}
implementation, a multikernel can easily span symmetric
and asymmetric cores.

In this paper, we report our experience in porting an existing, principled, well-designed
single-core kernel to a multikernel.
Hubris~\cite{HubrisRef} is an open-source microkernel designed and written by
the Oxide Computer Company to run in deeply-embedded systems
on MCUs with a single CPU core. It does not support
multiple cores natively.
We demonstrate:
\begin{enumerate}
    \item how principled single-core design leads naturally to clean, principled
        design that scales across cores;
    \item how minimal changes to the Hubris kernel can extend most of the Hubris
    \gls{ipc} guarantees across cores.
\end{enumerate}

We do this by extending the Hubris communication system to multiple
kernels using the novel concept of automatically instantiated
\emph{ghost tasks}, which both proxy \gls{ipc} requests between kernels but
also act to preserve priority scheduling semantics across cores.

We demonstrate the practicability of our approach by implementing a
representative embedded application: an industrial sensing pipeline with an
alarm and network reporting.
We show that by parallelizing the workload on two cores we can improve
throughput by 75\% with no loss in latency.

\section{Background} \label{sec:related-work}

Embedded systems play a critical role in modern computers, from
Internet-of-Things to server
management~\cite{Hill:TinyOS:2000,Costin:EmbeddedSec:2014,HWDumpsterFire,Chen:PMFault:2023,Cloudflare:ProjectArgus:2023,schuermann_tock_2025}.
As embedded software becomes increasingly complex, their operating systems must
provide stronger isolation and
robustness~\cite{Levy:Tock:2017,Heiser:seL4CorePlatform:2022,Amar:CHERIoT:2025,SockeyeSOSP26}.

% --- Embedded systems general ---
Modern embedded OSes typical adopt the \textbf{microkernel}
architecture~\cite{Levy:Tock:2017,schuermann_tock_2025,HubrisRef,Heiser:seL4CorePlatform:2022}.
By executing applications, system services and device drivers in separate
domains, stronger isolation can be achieved.
Furthermore, memory-safe languages are incorporated into embedded
systems~\cite{schuermann_tock_2025,HubrisRef,Cutler:Biscuit:2018,Hunt:Singularity:2007} to reduce the
likelihood of software faults.

Contrast to general-purpose OSes, deeply embedded systems often execute a
predefined set of tasks. Static resource allocation and fixed-priority
scheduling provides a simple and predictable
model~\cite{Paturel:seL4CorePlatform:2023,HubrisRef,Hoffmann:dOSEK:2015,Andronick:eChronos:2016}.
On top of that, \ipc mechanisms built with strict priority ordering provides
guarantees like deadlock freedom.

% --- Why multicore and why multikernel is a good approach towards it ---
Traditionally, embedded controllers are single-core. As computational
demands grow over time, \textbf{multicore microcontrollers} are increasingly adopted~\cite{wiznet-w5500-evb-pico2,NXP:MCXE32:2026,stm32h7}. For
example, sensor tasks are time sensitive. When co-located with compute-intensive
tasks on a core, they can lose their real time property.
Distributing tasks with
diverse priorities and timing requirements to multiple cores allows better
scheduling~\cite{Huang:MulticoreTock:2025,Frank:ArielOS:2025,Ghena:Embedded:2019}.
However, exploiting these additional computational resources should not corrupt
the safety guarantees provided by the existing embedded OSes.

\textbf{Multikernel} architectures~\cite{baumann_multikernel_2009} are
an appealing approach to evolve single-core embedded OSes to multicore.
In a multikernel, each core executes a different \emph{CPU driver}, a
standalone instance of a microkernel. CPU drivers communicate via
message passing. As the kernel state remains local, on-core behavior
of the OS is naturally preserved, leaving the challenge in
implementing \emph{cross-core \ipc}.

% --- Previous work on cross-core IPC ---
In some multikernels like Barrelfish, cross-core communication is performed by a dedicated Monitor
process~\cite{baumann_multikernel_2009}. Fast-path messages passing use
shared memory buffers set up by the Monitor.
In contrast, Helios~\cite{Nightingale:Helios:2009} extends
Singularity~\cite{Hunt:Singularity:2007} with remote message passing to
heterogeneous hardware by reusing the original \ipc interface, introducing
shadow endpoints representing the remote nodes.

Multikernel Tock~\cite{Huang:MulticoreTock:2025} extends
Tock~\cite{schuermann_tock_2025} while preserving the semantics of ownership
transfer in \ipc, while multikernel seL4~\cite{seL4MultikernelRFC}
extends seL4's on-core \ipc mechanism across cores with \glspl{ipi}.

Most of these approaches use \emph{asynchronous} \ipc between cores,
which is flexible but greatly relaxes the synchronization guarantees
provided by single-core synchronous \ipc.  The challenge is to avoid
introducing deadlocks and live-locks.

\section{Hubris}
\label{sec:hubris}

A Hubris deployment consists of the microkernel and a static set of
tasks, specified at compile time.  The microkernel is the only
component that runs in a privileged mode, schedules tasks using strict
priority, facilitates IPC
and handles interrupts. All tasks use a single kernel-thread, run in
userspace, and implement the rest of the OS. The only \emph{special
task} is the supervisor, which runs with the highest task priority,
and is treated specially by the kernel: it is started first, is
notified by the kernel if any other task crashes, and causes the
system to reboot if it exits or crashes itself.

\begin{figure}[tbp]
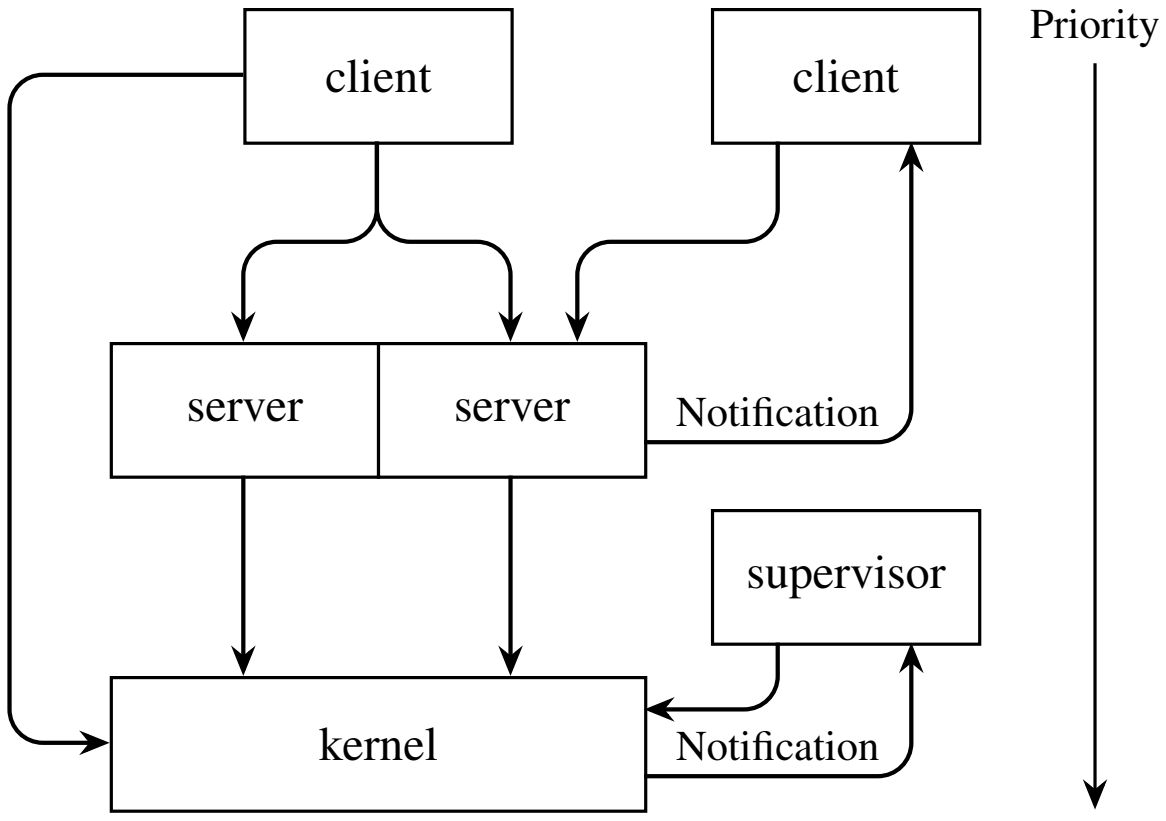

    \centering
\begin{prioipc}[width=0.9\linewidth]
    % tasks:  level = priority (1 is the top row), at = left edge on the grid
    \task[level=1,   at=4]{c1}{client}
    \task[level=1,   at=18]{c2}{client}
    \task[level=2,   at=0]{s1}{server}
    \task[level=2,   at=8]{s2}{server}
    \task[level=2.5, at=18]{sup}{supervisor}
    \task[level=3,   at=0, width=16]{k}{kernel}
    % calls go to a task of higher priority
    \call{c1}{s1, s2}
    \call[around=left]{c1}{k}
    \call{c2}{s2}
    \call{s1}{k}
    \call{s2}{k}
    \call{sup}{k}
    % notifications go to a task of lower priority
    \notify{s2}{c2}{Notification}
    \notify{k}{sup}{Notification}
    \priority{Priority}
  \end{prioipc}
    \caption{A Hubris application deployment}
    \label{fig:hubris_task_ipc_prio}
\end{figure}

The kernel is non-reentrant, and all interrupts are disabled in kernel
mode. Memory isolation is enforced by a \gls{mpu}: Hubris uses a flat
memory model with no virtual addresses.  Since tasks are statically
defined, each has a unique, pre-assigned region of physical memory.

The only safe way two tasks can communicate is via message passing.
IPC is split into two mechanisms: synchronous, blocking \emph{message
passing}, and asynchronous, non-blocking \emph{notifications}.
A client sending a synchronous message blocks until the server replies.
While two tasks can be statically configured to share memory, this is
an explicitly unsafe operation the programmer must opt into.
Such tasks must ensure the absence of priority inversion and deadlocks themselves.

\textbf{Message-based IPC}:
To prevent priority inversion, all message-based IPC  must flow
from a low-priority to a high-priority task.
The Hubris kernel currently does not enforce this rule, but IPC
semantics assume that all tasks comply.

All message-based IPC is synchronous, with a strict \emph{rendezvous}
point, meaning that the client blocks on sending and the server blocks on
receiving messages. The client unblocks only when the server
\emph{replies}, or it fails and is unable to reply.
Hubris exploits this guarantee for memory \emph{leases}, which are
described separately below.

The server can either perform an \emph{open} or \emph{closed} receive.
In an \emph{open} receive, the server will be woken up when a message from
\emph{any} task arrives.
In a \emph{closed} receive, the server will be woken up when a message from a
specific task arrives.
When the client and server \emph{rendezvous}, then the kernel copies the
client's message from the client's send buffer into the server's receive
buffer.

\textbf{Notifications}
are special IPC messages that are posted asynchronously from
one task to another.
To a receiver, a notification looks like an IPC message sent by the kernel.
Since the kernel cannot send a normal IPC message to any task without
inverting priority, all IPC messages from the kernel must be notifications.

Unlike regular IPC messages, notifications are completely
asynchronous, cannot cause priority inversion and thus have no
restrictions on sender-receiver priorities.  We therefore use
\emph{sender} and \emph{receiver} instead of \emph{client} and
\emph{server} when discussing notifications.

Each notification consists of a 32-bit bitmask, that is then
\emph{or}-ed with a per-task 32-bit receiver bitmask.
A client or the kernel can \texttt{post} a notification to a server at any point.
A receiver checks for notifications by calling \texttt{recv} and providing a
32-bit bitmask that specifies which notifications should wake up the task.

\textbf{Leases:} IPC messages have a size limit of 256 bytes.  To send larger amounts
of data, Hubris implements \emph{leases}.

A lease is a region of the client's memory to which server is granted
access via an IPC call \emph{while the client is blocked}. Because the
client could be unblocked while the server is handling the IPC, access to a
lease is checked at time of use.

When the client calls \emph{send}, it provides a list of \emph{lease
descriptors}.  These are by definition untrusted; the client can forge
a lease descriptor that points to an arbitrary location in memory.
Notably, the kernel does not verify whether the leases the client provided to
\emph{send} are valid.

The server refers to the leases it receives only by a combination of the
lending task's TaskID and an index into the list of leases that the lender
provided. This means the server cannot forge a lease.

Interacting with a lease requires the server to use either the
\texttt{borrow\_read} or \texttt{borrow\_write} syscall.
Only when the kernel handles one of these calls does it
actually check if the lender \emph{can} lend the memory the lease refers
to, and whether the borrower is permitted to read from or write it.
Lease access must be checked at time-of-use because even
though the client should be blocked and the server thus has exclusive
access to the leased memory, the client could be re-initialized at any point by
a higher-priority task, invalidating all the memory the client has
leased out.

When the server is re-initialized, it loses access to the \emph{lease} and the
client is unblocked.
When the client is re-initialized, the leases it lent out in its previous
generation become invalid.

\textbf{Task IDs and Generations:}
Hubris is designed as a high-availability system, which means that it has to
tolerate task failure.  Most tasks will, upon failure, be automatically
restarted by the supervisor.

How a task handles the failure of an interlocutor will depend: If the connection
is stateless the last communication can be retried, but if the connection
is stateful a new handshake may be required. Hubris does not limit task
behavior in this case, and tasks can react to the failure of another task
as they please.

However, there is \textit{a priori} no way for a task to tell whether its IPC
interlocutor has failed.
The \emph{generation} is Hubris' solution to uniquely identify a task not only
by its original image, but also by how many times it has failed: Each time a
task fails, its generation is incremented by one.
The task ID and generation pair then uniquely identify a task in time.
Even if a task fails and an interlocutor was not \texttt{send}ing or closed
\texttt{receive}ing at that time, later \texttt{send} and closed \texttt{receive} will fail
with the updated \emph{generation} of the other task.

When a task restarts, all other tasks that were either blocked on a \texttt{send}
to the failing task, or blocked on a closed \texttt{receive} from the failing
task, will return from their blocking operation with a \emph{dead
code}, indicating that the other task failed, and includes in it the
new \emph{generation} of the other task.

Four operations in Hubris can fail with a dead code: \texttt{send}, a closed
\texttt{receive}, \texttt{post}, and the \texttt{borrow} operations.
\texttt{reply} does not implement dead code behavior because the reply
will be dropped on the client's side. Open \texttt{receive} does not specify a
particular client, and thus has no notion of the expected generation of a
client. Instead, a message received after an open \texttt{receive} from an
outdated client will lead to the reply being silently dropped.
\begin{figure*}[!ht]
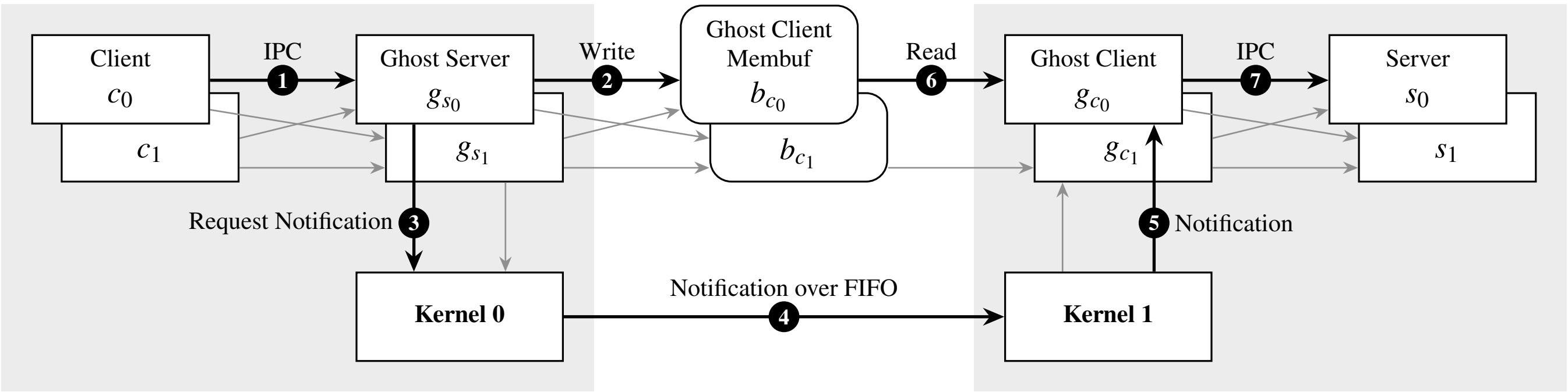

  \centering
   \begin{mkipc}[width=\textwidth]
    % stages, left to right:  {id}{title}{symbol}; \lane is 0 or 1
    \stage{c}{Client}{c_{\lane}}
    \stage{gs}{Ghost Server}{g_{s_{\lane}}}
    \stage[buffer]{b}{Ghost Client\\Membuf}{b_{c_{\lane}}}
    \stage{gc}{Ghost Client}{g_{c_{\lane}}}
    \stage{s}{Server}{s_{\lane}}
    % one kernel per core, underneath the ghost stages
    \kernel[attach=left]{k0}{Kernel 0}{gs}
    \kernel[attach=right]{k1}{Kernel 1}{gc}
    % the two cores (shaded regions, no label)
    \core{}{c}{gs}
    \core{}{gc}{s}
    % who may talk to whom (grey)
    \link{c}{gs}            % any client       -> any ghost server
    \link{gs}{b}            % any ghost server -> any buffer
    \link[paired]{b}{gc}    % buffer i         -> ghost client i only
    \link{gc}{s}            % any ghost client -> any server
    \link{gs}{k0}
    \link{k0}{k1}
    \link{k1}{gc}
    % the send c_0 -> s_0 (black, numbered in the order given)
    \step{c}{gs}{IPC}
    \step{gs}{b}{Write}
    \step{gs}{k0}{Request Notification}
    \step{k0}{k1}{Notification over FIFO}
    \step{k1}{gc}{Notification}
    \step{b}{gc}{Read}
    \step{gc}{s}{IPC}
  \end{mkipc}
    \caption{A multikernel IPC send from a client $c_0$ on core 0 to a server
    $s_0$ on core 1.} 
    \label{fig:multikernel-ipc-send}
\end{figure*}

\textbf{\texttt{REPLY\_FAULT}:}
Hubris assumes that tasks implement server APIs they interact with correctly,
because Hubris expects tasks to be tightly integrated with each other,
and deployed in a high-assurance embedded environment.

The Hubris kernel or a server can reply to a client with special
\texttt{REPLY\_FAULT} error code if they detect misuse of a server or kernel API.
For servers, inducing \texttt{REPLY\_FAULT} means using a syscall separate from
the normal ``reply''.

When asked to \texttt{REPLY\_FAULT} a task, or if the kernel decides to use one
itself, it induces a fault in the client task instead of allowing it to
continue. The supervisor task is then informed of the task's failure as usual,
and it can be re-initialized.

\section{Design}
\label{sec:design}

We instantiate an identical Hubris kernel on each core.

The two kernels keep no
state about tasks on the other core. On-core communication is unchanged,
both semantically and performance-wise, from a single core Hubris deployment.
Performance of on-core communication can nevertheless be affected by cross-core
communication.  We also make our requirements for task behavior explicit in
\autoref{subsec:task-behavior-requirements}.

Analogous to the Hubris IPC system, the Hubris kernels communicate
between themselves by asynchronous, unacknowledged events or commands
that require a response.
The three events they must support are:
\begin{enumerate*}[label=(\arabic*)]
\item delivering a notification to a local task (see
\autoref{subsec:icc-notifications}),
\item re-initializing tasks across cores, and
\item forwarding a fault.
\end{enumerate*}
The only commands with a required response are the borrow commands for reading
or writing the lease of a local task to or from a buffer (see
\autoref{subsec:icc-leases}).

The two kernels communicate with each other using two
unidirectional queues and a
cross-core \gls{ipi} mechanism.
One could implement cross-kernel communication with polling by
``co-designing'' the supervisor or another task to periodically perform a syscall
or kernel IPC, but this approach both confuses kernel and userspace
responsibilities, and is inefficient.

\subsection{Ghost tasks}
\label{subsec:design-ghost-tasks}

The key concept that enables transplanting single-core Hubris
configurations to multicore platforms is the \emph{ghost task}, used
to implement cross-core communication between processes.

Ghost tasks are instantiated for each task on the opposite core with
the same task ID and priority.  They function as proxies: when a
client sends a message or notification to a server on the other core,
it is instead sent to the ghost task. The server ghost task then
forwards the message to the client's ghost task on the other core. The
client's ghost task then acts for the client, and sends the
message to the real server.

\autoref{fig:multikernel-ipc-send} shows a multikernel send from a
client to a server on a different core using ghost tasks.  It also
shows a second client and server $c_1,s_1$, and how the two pairs can
interact.

Since they only forward messages, ghost tasks are
lightweight and impose little overhead or memory footprint for systems
with low core counts. Moreover, they minimize changes to the Hubris kernel.

However, ghost tasks also perform another vital function: by acting as
schedulable representatives of a process on a different core, they
permit Hubris strict priority-based scheduling to be extended across
cores, as described below.

\subsection{Transparent cross-core notifications}
\label{subsec:icc-notifications}

We implement cross-core notifications using cross-kernel
FIFO we introduced in the last sections, and the ghost tasks.

To illustrate the process, we work through an example: Client $c_0$ on core 0
posts a notification to server $s_0$ on core 1. On core 0, the Hubris kernel
transmits the notification normally to the ghost task $g_{s_0}$, which is
impersonating server $s_0$ with the same Task ID. ghost task $g_{s_0}$ then uses
a the forward notification syscall in kernel $k_0$. Kernel $k_0$ communicates
with kernel $k_1$ through the shared FIFO, and notifies kernel $k_1$ through an
\gls{ipi}. Kernel $k_1$ then reads the notification from FIFO, and posts it
locally to server $s_0$.

Ghost tasks also use cross-core notifications to wake each other and avoid polling
on shared buffers, detailed below.

\subsection{Synchronous inter-core communication}
\label{subsec:sync-icc}

We choose to implement synchronous message passing using ghost tasks
instead of the kernel, because message passing requires more
complicated state tracking, buffer management, and knowledge of the
tasks on the other core.

Instead of relying on the kernels, we move all handling of complex
message buffers into userspace, by introducing a ghost \emph{client} that ghost
tasks implement, in addition to the ghost server we introduced to intercept
notifications in \autoref{subsec:icc-notifications}. Each ghost client allocates
one buffer in shared memory, with two sections: one for IPC send messages, and
one for IPC replies. The application deployment configuration grants ghost
servers that communicate with a particular ghost client access to its shared
buffers.

To send an IPC, the client $c_0$ on core 0 initiates a normal IPC to the server
$s_0$ on core 1, which is locally directed at the ghost server $g_{s_0}$, as
with a notification.
The ghost server $g_{s_0}$ then writes the IPC message contents into the shared
buffer of the ghost client $g_{c_0}$.
The ghost server $g_{s_0}$ posts a cross-core notification to the ghost client
$g_{c_0}$.
The ghost client $g_{c_0}$ recovers the message and metadata
from the shared buffer, and starts an IPC send to the server $s_0$.
When the server $s_0$ replies, the ghost client $g_{c_0}$ is unblocked, and
writes the reply into the shared reply buffer. The ghost client $g_{c_0}$ then
notifies the ghost server $g_{s_0}$, which reads the reply from the shared
ghost client buffer and delivers it to the client $c_0$.

Ghost tasks must also flush their notification buffers and transmit them across
cores before they transmit a reply across cores. The reason for this is that a
notification can be posted by a higher priority task before the reply is sent,
but the ghost task may only be scheduled after both the notification and the
reply already arrived.

\textbf{Buffer management:} As a server may have an arbitrary number of
valid incoming messages, it is not clear how many buffer slots to allocate for a
ghost server so that it can maintain a queue of requests. On the other hand, a
client can have at most one valid message in-flight. We take advantage of this
hard bound and allocate one message buffer per ghost client.

Allocating one buffer per ghost client suffices: Once a client initiates an IPC
send it is blocked until it receives a reply. If the client is re-initialized
while it is blocked, then the message the client sent is invalidated. See
\autoref{subsec:icc-generations} for a description on how the ghost tasks catch up
with the generations of their counterparts if the client or server are
re-initialized.

The ghost client must be able to tell when a message was invalidated, because
it would otherwise be possible for a ghost client to send a partially
overwritten message to the server task. Because the client never sent this
message, this constitutes behavior that is inconsistent with single-core
Hubris. This scenario is possible if the ghost server writes a message to the
buffer, the client is re-initialized under our strict assumption that
re-initialization can happen at any point in time, the client sends another
message, and the ghost server  writes the message to the buffer.

Allowing the ghost server to overwrite messages in a ghost client's shared
buffer also avoids blocking the ghost server for an indeterminate time for the
ghost client to be ready to receive. While having the ghost server wait does not
strictly introduce behavior distinguishable with respect to single-core
execution, a ghost server is by its nature a high-priority task and could in the
worst case completely halt execution of other tasks on its core if it were to
have wait.

Allowing overwriting the message in the ghost client buffer
admits the possibility of starving the server of messages that could
have been delivered, but since they are all invalid after the client
re-initializes this constitutes valid behavior.

\begin{figure*}[tbp]  % tbp default
    \centering
    \resizebox{\textwidth}{!}{\input{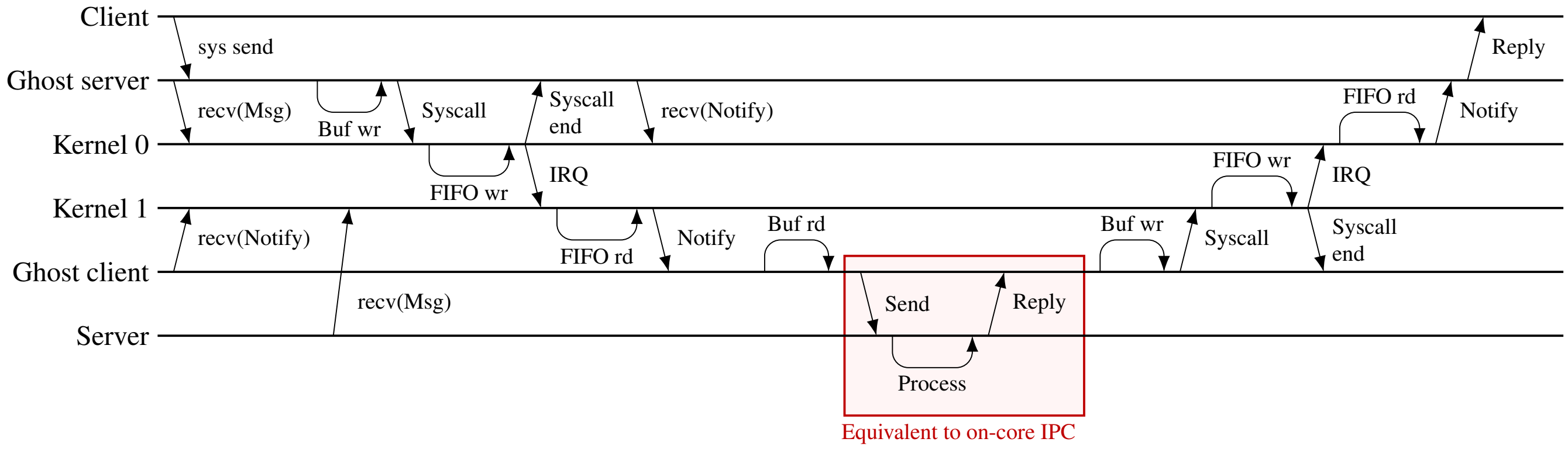}}
    \caption{
    Sequence diagram illustrating the steps involved in the
    happy path of a cross-core IPC send, with reply. The area marked in red
    shows equivalent process for an on-core IPC send with a reply. Note that
    each "send" and "reply" is technically another syscall to the respective
    kernel, but we show \emph{send}s pointing from client to server for clarity.
    While an on-core recv+send+reply involves only 3 syscalls in total,
    the equivalent cross-core operation takes 10 syscalls, 2 IRQs, two
    notification postings from kernels, writing an additional time from memory,
    to store and re-store it from the shared buffers.}
    \label{fig:beta-rpc-sequence}
\end{figure*}

\subsection{Leases}
\label{subsec:icc-leases}

Because leases (see \autoref{sec:hubris}) are accessed through syscalls
to ensure that the lender has not been re-initialized at the time-of-use of the
lease, handling cross-core leases requires synchronization between the Hubris
instances of the lender (client) and the server.
In particular, the server Hubris kernel instance must ensure that
\begin{enumerate*}[label=(\arabic*)]
    \item The client task on the client Hubris instance has not been
        re-initialized
    \item The client task on the client Hubris instance will not be
        re-initialized until after the syscall has completed.
\end{enumerate*}
We expect a Hubris kernel to be able to identify a lease's origin kernel in
almost all circumstances by the address range it points to, as each Hubris
kernel will manage a discrete, continuous address range. If this is not the
case, the implementation will have to do additional work to identify cross-core
leases.

We consider the following example: client $c$ on core 0 has sent a lease $l$ to
server $s$ on core 1. Both have a ghost task $g_{c},g_{s}$ on the respectively
other core. We call the kernel instance hosting the client $k_c$ and the kernel
instance hosting the server $k_s$.
$s$ now attempts to borrow the lease $l$.

Notably, the server kernel $k_s$ cannot use the state of the local ghost
client $g_{c}$ as a proxy for the state of the client $c$, because the ghost
client $g_{c}$'s generation and fault state may be out of sync with the client
task $c$. See \autoref{subsec:icc-generations} for details on fault propagation
and generation synchronization.

Because the ghost client $g_c$ is not a reliable enough guarantor of $c$'s
generation and fault state, server kernel $k_s$ has no choice but to enforce the
time-of-use checks by offloading the borrow operation to client kernel $k_c$.
Server kernel $k_s$ sends a borrow command to client kernel $k_c$, sends an
\gls{ipi} and waits for a response.
The client kernel $k_c$ can then locally and
\emph{atomically} check whether the client task $c$ is healthy, has the expected
generation, and is in the correct scheduler state expecting a reply.
The client kernel $k_c$ can perform this check action atomically because by
virtue of the kernel $k_c$ handling a cross-kernel syscall no other task may
run or re-initialize, and no other syscall may be handled simultaneously.

The downside of implementing cross-core lease access with blocking cross-kernel
syscalls is that both kernels $k_c$ and $k_s$ \emph{must block} until the
operation completes. The client kernel $k_c$ must block because it is handling
the cross-kernel syscall, and the server kernel $k_s$ must block because it is
non-re-entrant and the semantics of a Hubris syscall do not allow it to execute
another task in the meantime.

A server kernel $k_s$ blocking on a cross-kernel syscall must be able to accept
incoming messages generated before the other kernel received the syscall, and
handle them while waiting. A special case of this scenario is when both kernels
request a borrow operation on a lease from the other instance at the same time.

\subsection{Ghost task generation synchronization and fault propagation}
\label{subsec:icc-generations}

Generations are a Hubris mechanism to enforce that a client's IPC operation is
targeting a task that has not failed in the meantime.
If a task is \emph{re-initialized}, its
generation number is incremented.
Other tasks that were blocked on an IPC send with the task that was
re-initialized are unblocked with a \emph{dead code} that contains the new
generation number of the task. See \autoref{sec:design} for details on
generations and TaskIDs.

To keep generations in sync, we mirror two Hubris kernel operations across
cores:
\begin{enumerate*}[label=(\arabic*)]
\item Faults and
\item Re-initializations
\end{enumerate*}

\textbf{Fault mirroring:} Faults in Hubris, with the exception of
\texttt{REPLY\_FAULT} are not observable outside of the task that faults. This is
an implementation detail that diverges from the documentation. The reason for
this is that it is not actually clear how to implement observable faults in
Hubris.

Our generic solution, whether or not faults become observable, is to mirror
\emph{all} faults across the two kernels: Whenever a kernel is about to fault a
local task, it also sends a fault event to the other kernel, with the same Task
ID and generation.

If an application task on core $i$ is faulted, this mechanism automatically
faults the corresponding ghost task on core $j$ as well. If the ghost task on
core $j$ faults, which we assume only happens if the ghost task receives a
\texttt{REPLY\_FAULT}, the fault mirroring will also fault the corresponding real
task on core $i$.

This design covers all sources of faults, whether explicit via syscalls or
\texttt{REPLY\_FAULT} responses, or a task's own panic.

\textbf{Re-initialization mirroring:} Re-initializations have to be mirrored in
addition to faults, because the two are discrete events: A task can be
re-initialized without having been faulted. If re-initialization was not
mirrored and handled in userspace, a task could fault, re-initialized, and then
fault again. We would then have to ensure that any local re-initialization on
the other core happens exactly between the two kernel-delivered fault events,
which is difficult to accomplish in a userspace supervisor task.

Thus, \system also mirrors re-initializations across cores. Whenever a
task is re-initialized, the local kernel mirrors the event, and sends it across
cores to the other kernel, which then applies the event locally.

\subsection{Requirements for task behavior}
\label{subsec:task-behavior-requirements}

With \system ghost tasks, restart and fault mirroring can change the precise
semantics of cross-core syscalls compared to their on-core equivalent, task
configurations with cross-core components must ensure that the following hold
true for tasks that communicate across cores:

\begin{enumerate}
\item Tasks assume that any other task can fail or restart at any point in its
execution.
\item Tasks do not make further assumptions about the meaning of a deadcode
other than that the server has restarted, and that their specific request did not
complete. This is because if a server restarts after a \emph{reply}, the
re-initialization can overtake the reply across cores and invalidate the reply.
Here the server restarts after the reply, but the client still gets a deadcode,
which would not happen on a single-core system.
\item Tasks do not rely on implicit or explicit priority inversions. If they do,
they must carefully check that they still hold in the presence of ghost tasks.
Examples are relying on the relative priority of tasks as a mutual exclusion
mechanism, or a high-priority lock server that only replies if the lock has been
granted. This lock server design relies on immediate delivery of replies, which
does not hold in the presence of ghosts across cores and can deadlock.
\item Tasks do not assume that relative single-core scheduling order of tasks
guarantees a relative ordering of the sends, notifications, or replies
\emph{between} those tasks. This is because cross-core tasks are scheduled by
independent, priority-first schedulers that may schedule ghost and application
tasks in orders that are not possible on a single core, and thus re-order
replies and notifications.
\end{enumerate}

\section{Implementation}
\label{sec:implementation}

\begin{figure*}
\centering
\tikzset{cores/.append style={execute at end picture={
\coordinate (mid) at (current bounding box.center);
\path ([yshift=-2.1cm]mid) -- ([yshift=2.1cm]mid);}}}
\begin{subfigure}[t]{0.12\textwidth}
\centering
\begin{tikzpicture}[cores]
  \drawcores{1}{2}

  % Tasks
  \tasknode{c}{$c$}{0}{0}
  \tasknode{s}{$s$}{0}{1}

  % IPC Arrows
  \draw[ipc] (c)  -- (s);
\end{tikzpicture}
\caption{\emph{on-core alone}}
\label{eval:microbench:single-core}
\end{subfigure}
\hfill
\begin{subfigure}[t]{0.12\textwidth}
\centering
\begin{tikzpicture}[cores]
  \drawcores{1}{2}

  % Tasks
  \tasknode{c}{$c$}{0}{0.5}
  \tasknode{s}{$s$}{1}{0.5}

  % IPC Arrows
  \draw[ipc] (c)  -- (s);
\end{tikzpicture}
\caption{\emph{cross alone}}
\label{eval:microbench:cross-core-single}
\end{subfigure}
\hfill
\begin{subfigure}[t]{0.12\textwidth}
\centering
\begin{tikzpicture}[cores]
  \drawcores{1}{2}

  % Tasks
  \tasknode{c0}{$c_0$}{0}{0}
  \tasknode{s1}{$s_1$}{0}{1}
  \tasknode{c1}{$c_1$}{1}{0}
  \tasknode{s0}{$s_0$}{1}{1}

  % IPC Arrows
  \draw[ipc] (c0)  -- (s0);
  \draw[ipc] (c1)  -- (s1);
\end{tikzpicture}
\caption{\emph{cross crossed}}
\label{eval:microbench:cross-core-crossed}
\end{subfigure}
\hfill
\begin{subfigure}[t]{0.12\textwidth}
\centering
\begin{tikzpicture}[cores]
  \drawcores{1}{2}

  % Tasks
  \tasknode{c0}{$c_0$}{0}{0}
  \tasknode{c1}{$c_1$}{0}{1}
  \tasknode{s0}{$s_0$}{1}{0}
  \tasknode{s1}{$s_1$}{1}{1}

  % IPC Arrows
  \draw[ipc] (c0)  -- (s0);
  \draw[ipc] (c1)  -- (s1);
\end{tikzpicture}
\caption{\emph{cross straight}}
\label{eval:microbench:cross-core-straight}
\end{subfigure}
\hfill
\begin{subfigure}[t]{0.12\textwidth}
\centering
\begin{tikzpicture}[cores]
  \drawcores{1}{2}

  % Tasks
  \tasknode{c0}{$c_0$}{0}{0}
  \tasknode{s0}{$s_0$}{0}{1}
  \tasknode{c1}{$c_1$}{1}{0}

  % IPC Arrows
  \draw[ipc] (c0)  -- (s0);
  \draw[ipc] (c1)  -- (s0);
\end{tikzpicture}
\caption{\emph{shared oncore}}
\label{eval:microbench:shared-oncore}
\end{subfigure}
\hfill
\begin{subfigure}[t]{0.12\textwidth}
\centering
\begin{tikzpicture}[cores]
  \drawcores{1}{2}

  % Tasks
  \tasknode{c0}{$c_0$}{0}{0}
  \tasknode{c1}{$c_1$}{0}{1}
  \tasknode{s0}{$s_0$}{1}{0}

  % IPC Arrows
  \draw[ipc] (c0)  -- (s0);
  \draw[ipc] (c1)  -- (s0);
\end{tikzpicture}
\caption{\emph{shared offcore}}
\label{eval:microbench:shared-offcore}
\end{subfigure}
\hfill
\begin{subfigure}[t]{0.12\textwidth}
\centering
\begin{tikzpicture}[cores]
  \drawcores{1}{3}

  % Tasks
  \tasknode{c0}{$c_0$}{0}{0}
  \tasknode{s0}{$s_0$}{0}{1}
  \tasknode{c1}{$c_1$}{0}{2}
  \tasknode{s1}{$s_1$}{1}{0}

  % IPC Arrows
  \draw[ipc] (c0)  -- (s0);
  \draw[ipc] (c1)  -- (s1);
\end{tikzpicture}
\caption{\emph{offload}}
\label{eval:microbench:offload}
\end{subfigure}
\caption{Microbenchmark Hubris configurations. $c_i$ are clients, $s_i$ are
servers.}
\label{eval:microbench:configurations}
\end{figure*}

We now discuss our implementation and its design choices.

Our target platform is a representative embedded system: a
W5500-EVB-Pico 2 with an RP2350 SoC~\cite{rp2350} and a Wiznet W5500
networking offload chip~\cite{wiznet-w5500-evb-pico2}.  The RP2350 has
access to 512KB of SRAM and 2MB of flash. We use two ARM Cortex-M33
cores and their hardware message-passing FIFOs exclusively. We
configure the system clock at 150MHz, and the reference clock at
48MHz, through the PLL subsystem. The cores share a 12MHz crystal
oscillator as a clock source.
To avoid the slow flash entirely, we load all kernel and task images into RAM,
and execute them from there.

Core 0 of the RP2350 always boots first. The supervisor on core 0 starts
the bringup of core 1. As part of the bringup, the two supervisors synchronize
and wait for each other.

We first detail how we implement notifications, then
explain how we implement ghost tasks, and why only a single pair of
buffers per ghost client is sufficient. Finally, we consider the
limitations of our implementation.

\subsection{Inter-kernel communication}
The RP2350 features banked cross-core FIFOs which we use instead of shared
message buffers and explicitly triggered \Gls{ipi}. We do not have
to reserve SRAM for shared kernel buffers.
Cross-core events and command-response are implemented by writing to the
cross-core FIFOs, handling the respective interrupt on the receiving core and
reading the serialized messages from the FIFO.

\subsection{Sending inter-core notifications with IPIs}
\label{subsec:icc-ipi}

The implementation of Hubris notifications on a single core was
described in \autoref{subsec:icc-notifications}.  \emph{Inter-core}
notifications do not fit naturally in the Hubris IPC model, since
a single Hubris kernel routes interrupts directly to a pre-defined
userspace task, whereas \system must smartly route inter-core notifications to the
task that the client requested.

We extend the Hubris kernel with the ability to receive an \gls{ipi} request, to send
an \gls{ipi} to another kernel, and to send a notification based on a received
\gls{ipi}.
The \gls{ipi} request allows a task to request a notification be sent to a task of
another instance. This mechanism is kept general-purpose, to allow using it
both for notifying an arbitrary task across cores, but also allow use in our
inter-core IPC implementations.

A task requests an inter-core notification via a syscall.

In our implementation, we do not use a shared kernel buffer,
and instead use banked cross-core message FIFOs. When the sending kernel handles
the syscall, it serializes the notification task id and metadata and
writes it to the FIFO, which triggers an interrupt on the receiving instance.
The receiving instance reads the task id and notification metadata from the FIFO,
and posts the notification locally.

The implementation also reserves two bits in the Hubris notification
mask for pairs of ghost tasks to wake each other up with. Each bit
signifies either a send or a reply event.
These bits are considered reserved, and regular tasks may not use them in our current
implementation.

\subsection{Ghost task IPC with sequence locks}

We implement the ghost buffers using sequence locks.

The cross-core IPC implementation as illustrated in
\autoref{fig:beta-rpc-sequence} has five buffers involved in a one-way message
transmission:
\begin{enumerate*}[label=(\arabic*)]
    \item The message first resides in the send buffer of the client.
    \item The kernel copies the message into the receive buffer of the
        ghost server.
    \item The ghost server copies the message into the receive buffer of the
        ghost client: The receive buffer of the ghost client implements a
        sequence lock: The ghost server atomically increments a sequence number
        associated with the receive buffer before copying the message into the
        ghost client receive buffer, and increments it again after it finished
        writing. This way, the sequence lock is odd whenever the ghost server is
        writing.
    \item The ghost client copies the message into a local buffer. The ghost
        client checks before and after copying the message from the shared
        receive buffer into the local buffer whether the sequence number has
        changed, and abandons the read if it has. The sequence lock ensures that
        the ghost client never reads an invalid message.
    \item The ghost client can additionally detect an out-of-date message by the
    generation number in the buffer message.
    \item The kernel then copies the message from the ghost client local buffer
        to the final receive buffer of the server.
\end{enumerate*}

\subsection{Ghost task generation and placement}

We also built a toolchain that takes configurations
defining a multikernel application as a reference to a kernel version, and
tasks allocated to one of two cores. The toolchain then generates the
corresponding singlecore Hubris applications with ghost tasks, whose indices
match the indices of the tasks they represent.
We provide reference ghost task implementations that can be re-used as-is.

\subsection{Cross-core borrowing}

The borrower's kernel decides based on the address range of a lease whether
it is an on-core or cross-core borrow. If it is a cross-core borrow, the
borrower's kernel sends a borrow command over the hardware FIFO and blocks,
waiting for incoming FIFO messages. Any event message other than the borrow
response is handled immediately, including receipt of another cross-core
borrow command.

The lender's kernel receives the borrow command in an interrupt handler,
performs the borrow operation and replies with success, a dead code or defect.
Additionally, the kernel can fault the lender, as on a single core.

In order to send a serialized version of the lease information the client
provided to the ghost server to the ghost client, our implementation adds a
syscall that allows recovering lease information that is usually not exposed to
the server. Because even this lease information stored in the kernel is
untrusted and checked at time-of-use, this additional syscall does not pose a
direct security risk. It
does, however, expose the address of the lease to the server, which it would not
usually have access to. Our implementation does not currently enforce that only
ghost tasks can use this syscall.

\subsection{Limitations}

Our implementation only supports two homogenous cores, and we require that
the two cores share an address space.
The design is not in principle limited to a specific number of cores, though the
number of ghost tasks required scales poorly with antagonistic deployment
patterns.

Our approach is also limited by the low-level trust between kernels, ghosts, and
supervisors. The trust placed in the ghost tasks could be removed by having the
kernel take over as the only intermediary in cross-core communication, improving
performance at the cost of tighter locking of the kernels, a less clean
separation of concerns, and a larger attack surface against the kernel.

\subsection{Usage of AI agents}

We used AI agents in implementing, debugging, and validating our implementation.
All implementation code generated by an agent was reviewed prior to inclusion.
AI agents were used to validate parts of the design, and find bugs or corner
cases. Additionally, AI agents were used for developing a benchmarking pipeline,
and to generate code for plots. The TikZ code generating some of the figures in
the paper was generated using an AI agent.

No AI tools were used for the text of the paper.

\section{Evaluation}
\label{sec:evaluation}

We first evaluate our implementation with a series of microbenchmarks to
establish and characterize the performance benefits of our design.
We then demonstrate that, using our implementation, a real
application can take advantage of the performance benefits of an
additional core without requiring any changes, using the example of a
industrial smart IoT sensor.

\subsection{Contention microbenchmarks}

We use microbenchmarks to demonstrate how contention on
core time and IPC resources affects the performance of tasks
communicating on cores and across cores. We also show how Hubris'
strict priority scheduling affects the IPC performance of tasks with
the same priority.

We start by comparing Hubris' message-based IPC with lease-based IPC.
We evaluate with empty replies, making them comparable to leases
with a copy in the server, and measure 100 iterations per boot, for 3
boots.

\autoref{eval:microbench:configurations} visualizes all the
configurations the microbenchmarks deploy. Client tasks have lower
priorities than server tasks, so that they can send IPC messages to
the servers.

\begin{figure}[tbp]
\centering
\includegraphics{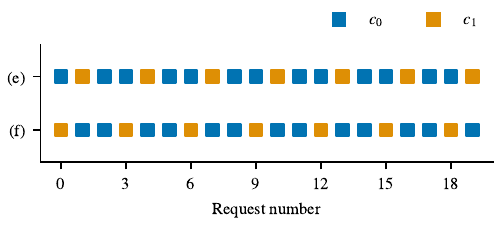}
\caption{Service order of request from $c_0$ and $c_1$ to server 0 for two
configurations \autoref{eval:microbench:shared-oncore} and
\autoref{eval:microbench:shared-offcore}}
\label{eval:microbench:service-order}
\end{figure}

\subsubsection{Message-passing baseline}
% What does this experiment show
We start with the baseline performance of on-core and cross-core IPC.
% Experimental procedure
We run two experiments:
\begin{enumerate*}[label=(\arabic*)]
        \item One client-server pair on core0
          (\autoref{eval:microbench:single-core}), and
        \item A client-server pair with $c_0$ on core0, and $s_0$ on core1,
                such that communication between the two crosses cores (\autoref{eval:microbench:cross-core-single})
\end{enumerate*}

% Describe the results

\begin{figure}[tbp]
    \centering
    \includegraphics{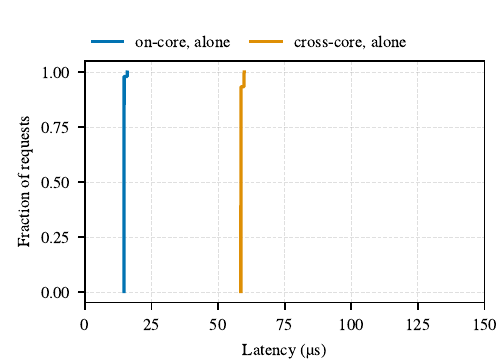}
    \caption{Latency CDF without contention. \emph{alone} configurations, 2B messages.}
    \label{fig:microbench-cdf-alone}
\end{figure}

The latency distributions (\autoref{fig:microbench-cdf-alone}) for
both on-core and cross-core messages are tight around their respective
medians.  Sending a 256B message has a $1.6\mu s$ latency
penalty for on-core messages and $6.4\mu s$ for cross-core
messages, overheads of $11.3\%$  and $10.9\%$ respectively.
For both message sizes, sending a cross-core message increases latency
$4\times$ over sending it on-core.

% Interpret the results

We conclude that up to 256B, sending
additional data within a message carries only minimal overhead.
The $4\times$ overhead for cross-core messaging matches our expectation:
a cross-core message consists of two regular on-core IPC send/receive
pairs, and two cross-core hops.
This represents a solid baseline performance for our IPC
mechanism, and demonstrates that there is promise in offloading
computation on another core, even if IPC messages have to be
exchanged.

\subsubsection{Message-passing multi-server contention}
% What does this experiment show?

Having established uncontended baseline performance, we can now compare the
impact of contention between multiple client-server pairs.
We evaluate two scenarios.

% Experimental procedure

\begin{figure}[tbp]
    \centering
    \includegraphics{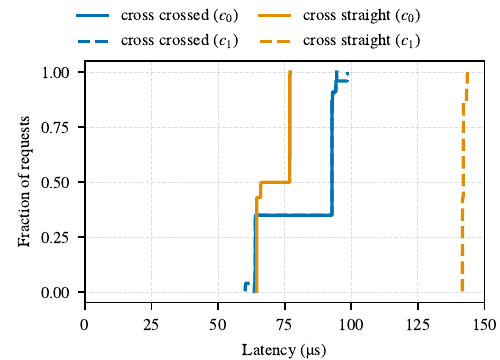}
    \caption{Latency CDF with contention by a second client-server pair.
    \emph{cross} configurations, 2B messages.}
    \label{fig:microbench-cdf-cross-pairs}
\end{figure}

The first configuration is a client-server pair $c_0,s_0$ across two
cores, with $c_0$ on core0 and $s_0$ on core1. In addition, a second
client-server pair, $c_1$ on core1 and $s_1$ on core0, causes
contention (\autoref{eval:microbench:cross-core-crossed}).
Here, both clients have almost identical latency characteristics: A
``fast group'' of messages with a latency of $64\mu s$ and a ``slow
group'' with a latency of $92.8\mu s$
(\autoref{fig:microbench-cdf-cross-pairs}), because neither
client-server pair has a scheduling advantage over the whole trace.

The second configuration is  a client-server pair $c_0,s_0$ across two
cores as before, with $c_0$ on core0 and $s_0$ on core1, but with a
second client-server pair deployed in a matching
configuration, with $c_1$ on core0 and $s_1$ on core1
(\autoref{eval:microbench:cross-core-straight})

With two clients on the same core send messages to servers on the other
core, client $c_0$ also has a slow- and a fast-group, but the fastest $c_1$
latency at $141.7\mu s$ is $1.8\times$ that of the slowest $c_0$ latency at
$77.0\mu s$.
In this case, $c_0$ comes first in the task list after
the ghost tasks and server, and
has the same priority as $c_1$, which leads to it being treated preferentially.
$c_1$  is only scheduled when every other task on core 0 is blocked.
Every time there is a
choice between any task associated with $c_0$ and $c_1$, including any of the
ghosts and servers, the $c_0$ task wins the tie by being first in the task list
after the ghost tasks and servers.
This leads to a scenario where per two messages served for $c_0$, $c_1$ only
has a single message served.

% Interpret the results
To conclude: while the performance of individual tasks can drop in adverse contention
scenarios with other client-server pairs, we have demonstrated that even in
the worst case, latency only increases $2.4\times$ over the cross-core baseline.

\subsubsection{Message-passing shared-server contention}
% What does this experiment show?

In many Hubris applications, tasks share servers between each other.
In the following two benchmarks, we show the contention characteristics of
tasks that share a server, and have to contend for its resources.
%
% Experimental procedure
%
We evaluate two scenarios:
\begin{enumerate*}[label=(\arabic*)]
\item Two clients $c_0,c_1$ and a server $s_0$, such that $c_0$ and $s_0$ share
core0, and $c_1$ is deployed on core1. Unlike the previous configurations, there
is no $s_1$, so both clients use server $s_0$ (\emph{shared oncore}, \autoref{eval:microbench:shared-oncore}).

\item Two clients $c_0,c_1$ and a server $s_0$, such that $c_0$ and $c_1$ are
both deployed on core0, and $s_0$ on core 1 (\emph{shared offcore}, \autoref{eval:microbench:shared-offcore}).
\end{enumerate*}

% Describe the results

\begin{figure}[tbp]
    \centering
    \includegraphics{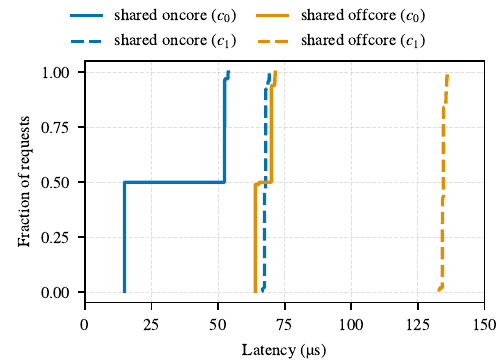}
    \caption{Latency CDF with contention on a shared server. \emph{shared}
    configurations, 2B messages.}
    \label{fig:microbench-cdf-shared}
\end{figure}

\emph{Shared oncore} $c_0$ also exhibits the fast-group characteristics of cross-core crossed,
but even more so: $50\%$ of messages have only $14.9\mu s$
of latency for 2B payloads, and $16.6\mu s$ for 256B payloads
(\autoref{fig:microbench-cdf-shared}). These latency
figures are equivalent to uncontended single-core message latencies.
The slow-groups have latencies of $52.4\mu s$ and $57.4\mu s$.
Due to timings and priority, the service order at $S$ means that $c_0$ gets
around $\frac{2}{3}$ of the server slots at $S$, while one third goes to $c_1$.

\emph{Shared offcore} $c_0$'s latency roughly matches that of $c_1$ in the oncore
scenario. In comparison to \emph{shared oncore} $c_0$, the fast-group and slow-group are much
closer together.

\autoref{eval:microbench:service-order} shows the traced service order of
messages sent to $s_0$ from $c_0$ and $c_1$, and why
client $c_0$ outperforms client $c_1$ despite equivalent priorities. On a single core,
$c_0$ would completely starve $c_1$ of work, because it is always ready to send
immediately after a reply.

In \emph{shared offcore}, where $c_0$ and $c_1$ share a core, they both have the same uncontended latency
to $s_0$. Both on core0 and core1, $c_0$ comes first in the task list after the
high-priority ghost tasks and servers. On core0,
when the ghost task $g_{s_0}$ yields and both $c_0$ and $c_1$ are runnable,
$c_0$'s lower task id breaks the tie. On core1, when $s_0$ yields, ghost task
$g_{c_0}$ is again first in the tasklist, and beats the priority tie with
$g_{c_1}$, although it can happen that the ghost $g_{c_0}$ for $c_0$
is idle, which can allow one of $c_1$'s messages to be serviced by $s_0$.

In \emph{shared oncore}, where $c_0$ runs on the same core as $s_0$,
$c_1$'s ghost $g_{c_1}$ is the first task in the task list after $s_0$, ensuring
that $c_1$ gets to send a message. $c_0$ gets more task slots in this case
purely because its round trip time is shorter than
$c_1$, which must perform a cross-core hop.  This explains the $50\%$
fast-group: every second request of $c_0$ gets delivered directly to
$s_0$, while $c_1$ and its ghost tasks are busy on the other core.

The reasons $c_0$ outperforms $c_1$ in each benchmark are lower natural
latency in the first, and the strict priority schedulers tie-breaker rule in
the second.

% Interpret the results

To conclude: with \system, equal-priority tasks can share a server.
This is more difficult to accomplish under single-core Hubris, because the task
that is first in the task list would always be preferred to the later task.
If a preferred client is always ready to send, it always will.
Moreover, shared servers are viable even across multiple cores.

\subsubsection{Message-passing offloading contention}
% What does this experiment show?

We now evaluate a new scenario made possible by the
multikernel:
% Experimental procedure
two client-server pairs, with one pair $c_0,s_0$ entirely on core
0. The second client $c_1$ is on core 0, but communicates with an
``offloaded'' server $s_1$ on core1 (\autoref{eval:microbench:offload})

\begin{figure}[tbp]
    \centering
    \includegraphics{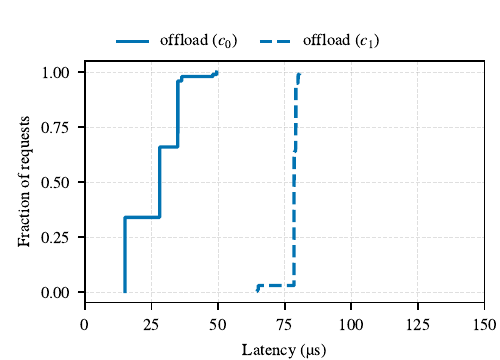}
    \caption{Latency CDF for an offloaded client-server contending with a local
    client-server pair. \emph{offload} configurations, 2B messages.}
    \label{fig:microbench-cdf-offload}
\end{figure}

% Describe the results
The offloaded client-server pair has a latency overhead of about $34\%$ for most
requests over the cross-core baseline at 2B payloads (\autoref{fig:microbench-cdf-offload})
The local client-server pair has a p99-latency of $48.0\mu s$, about a $3.0\times$
slowdown compared to p99 baseline on-core messages.

% Interpret the results

When contending with a local client-server pair, an offloaded client-server pair
experiences only minor latency increases, while the local client-server pair's
worst-case latency is about equivalent to an uncontended cross-core roundtrip.

The offloaded client-server pair's latency is barely impacted because
core 1 is completely uncontended, and that $c_1$ only has to wait for
$c_0$ to block, which happens very quickly thanks to the low
round-trip latency of the local client-server pair.

To conclude: the multikernel IPC implementation can
allow offloading local work, based purely on the latencies of small
messages by the offloaded task, and that the cost to local tasks is not
prohibitively high.

\subsubsection{Leases}

% What does this experiment show?
Hubris leases are optimized for transferring large amounts of data, at the cost
of a small additional overhead to message size and requiring an additional
syscall when reading or writing.
We demonstrate that our multikernel implementation of leases is a
competitive way to transfer large payloads across cores.
%
% Experimental procedure
%
We apply the same microbenchmarks as the previous experiments to
lease-based IPC.

% Describe the results

\begin{figure}[tbp]
\centering
\includegraphics{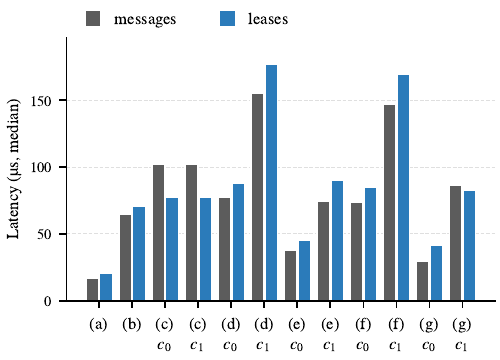}
\caption{Microbenchmark suite run with leases and a 256B message-sized payload.
Labels relative to equivalent \emph{message-passing}}
\label{eval:microbench:lease-latency-speedup-256B}
\end{figure}

As \autoref{eval:microbench:lease-latency-speedup-256B} shows, for
small 256B messages, the maximum
relative slowdown of any client in our microbenchmark suite is $1.4\times$ over
simple message passing. The two \emph{cross crossed}
clients and the offload client $c_1$ even \emph{speed up} relative to
messages with a $0.76\times$ slowdown relative to the slow group for \emph{cross crossed} and
$0.95\times$ for offload's $c_1$.

\begin{figure}[t]
\centering
\includegraphics[width=0.95\linewidth]{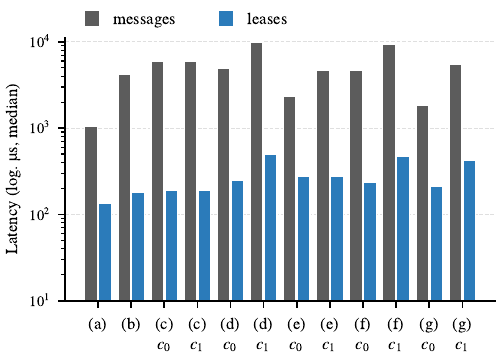}
\caption{Microbenchmark suite run with leases, and a 16kB payload. Labels
relative to equivalent \emph{message-passing}}
\label{eval:microbench:lease-latency-speedup-16384B}
\end{figure}

For 16KiB payloads,
\autoref{eval:microbench:lease-latency-speedup-16384B} shows
across-the board speedups of $31\times$ and $7.8\times$ over
message-based IPC.

% Interpret the results
These large speedups are because, above 256B payloads,
message-based IPC must send $\frac{\text{payload}}{256B}$
messages, incurring a full round-trip each time, while the leases perform a
single, optimized copy in kernel space.

To conclude: leases are useful for ferrying larger amounts of data
above the message granularity, especially between cores where message
latency is higher.

\subsection{Complete IoT application}

% What does this experiment show?
We now demonstrate that a non-trivial Hubris workload can be deployed
unmodified across multiple cores on \system such that it benefits from the additional
capacity, while preserving performance isolation of critical tasks.
We also show the limits of our approach by analyzing the performance
of a poorly-split workload.

% Experimental procedure
We assemble a simple smart, industrial IoT sensor application with analysis,
control and reporting duties. Sensor readings flow through a 6-task pipeline,
which forks after the first two states into an alarm path and a reporting path.
The stages are as follows:

\textsc{sensors} generates a triangle wave, simulating sampling an
ADC at a configurable rate.  It also generates alarm events that can be traced to
\textsc{control}.

\textsc{analysis} performs preliminary analysis of the signal and
forwards the results to \textsc{control}. It also notifies
\textsc{spectrum} that data is available for further analysis.

\textsc{control} Consumes data from \textsc{analysis} and makes a
control decision to either raise an alarm or not.

\textsc{spectrum} Performs FFT on the data acquired from \textsc{analysis}
and forwards the resulting data to \textsc{reporter}.

\textsc{reporter} Runs a simple CRC-32 on the data it receives from
\textsc{spectrum} and forwards it to \textsc{net}.

\textsc{net} is a driver for the W5500, using the hardware-offloaded
    TCP stack to send the data to the benchmark host.

This application has two goals.  The highest priority is performance
isolation of the alarm pipeline (from \textsc{sensors} to
\textsc{control}) to maintain stable alarm latency.  The secondary
goal is to maximize the rate at which analyzed sensor data blocks are
sent out over the network, and minimize the number of dropped/missed
blocks.

We deploy these tasks in four configurations:
\begin{itemize}
\setlength{\itemsep}{-1.5mm}
    \item \emph{single} puts all tasks on the same core.
    \item \emph{split} puts \emph{reporter} and \emph{net} on core 0, others
      on core 1.
    \item \emph{crossalarm} is \emph{split}, but with \emph{control} on
    core 0 to demonstrate that the cross-core communications maintains task
    priority, and show the cost of a cross-core jump for alarm
    latency.
    \item \emph{badsplit} is a variant of \emph{split} that puts \emph{spectrum}
    on core 0, which separates the alarm and reporting pipelines,
    but puts \emph{spectrum}'s heavywheight FFT computation on the already
    loaded core 0.
\end{itemize}

\begin{table}[htbp]
  \centering
  \footnotesize
    \caption{Per-configuration task allocations to cores.}
    \label{tab:macrobench-stream}
    \begin{tabular}{p{1cm}RR}
        config & core 0 & core 1 \\
        \midrule
        single & \textsc{sensors}, \textsc{analysis}, \textsc{control}, \textsc{spectrum}, \textsc{reporter}, \textsc{net} & \\
        \midrule
        split & \textsc{net}, \textsc{reporter} & \textsc{sensors}, \textsc{analysis}, \textsc{control}, \textsc{spectrum}\\
        \midrule
        cross-alarm & \textsc{net}, \textsc{reporter},
        \textsc{control} & \textsc{sensors}, \textsc{analysis}, \textsc{spectrum}\\
        \midrule
        badsplit & \textsc{net}, \textsc{reporter}, \textsc{spectrum} & \textsc{sensors}, \textsc{analysis}, \textsc{control} \\
    \end{tabular}
\end{table}

We deploy on one or both ARM M33 cores of the RP2350 SoC on a Wiznet
W5500-EVB-Pico2.   We vary the period of readings performed by
\textsc{sensors} and measure 100 sample windows per boot, with 10 boots.

% Describe the results

\begin{figure}[tbp]  % tbp default
    \centering
    \includegraphics{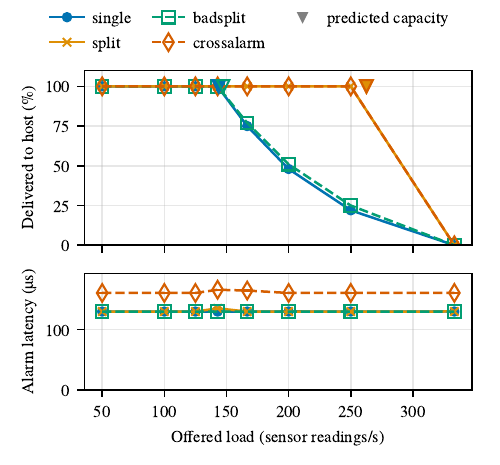}
    \caption{All configurations maintain alarm latency throughout. \emph{split}
    and \emph{crossalarm} maintain reporting throughput until core 0
    saturates, while \emph{single} and \emph{badsplit} saturate one
    core much earlier.}
    \label{fig:macrobench-stream}
\end{figure}

\autoref{fig:macrobench-stream} shows that all configurations maintain
a consistent alarm latency, although \emph{crossalarm} has a $24\%$
higher alarm latency, due to the additional hop to \textsc{control} on
the other core.

All configurations eventually sacrifice the throughput of the lower priority
reporting path to maintaining low alarm latency.
Configurations with favorable task splits across cores, \emph{including
crossalarm}, can keep up with sensor rates up to 250 readings per second.
Configurations with unfavorable task splits, like \emph{single} and
\emph{badsplit}, start degrading much earlier at about 140 readings per second.

Comparing the two classes of configurations, \emph{split} and \emph{crossalarm}
can maintain a $1.75\times$ higher measured throughput than \emph{badsplit} and
\emph{single}.

% Interpret the results

The performance isolation of the alarm path is achieved in all configurations
by a combination of
\begin{enumerate*}
    \item strict priority scheduling of Hubris
    \item the cross-core IPC mechanisms correctly implementing Hubris priorities
    across cores.
\end{enumerate*}

\emph{split} grants the starved \textsc{net} and \textsc{reporter} tasks their own
core and can thus maintain a higher throughput.
\emph{crossalarm} matches the improved sensor reading rate of \emph{split}
because even though \textsc{control} demands the same core as \textsc{net} and
\textsc{reporter}, it retires quickly.
\emph{badsplit} overloads core 0 and underuses core 1, with
performance similar to a single core.

To conclude, a real workload benefits from the increase
in capacity, and performance isolation of multiple cores, using the \system
multikernel IPC system.

\section{Conclusion}
\label{sec:conclusion}

As the capacity and performance isolation demands of embedded applications
become more complex, and hardware vendors are starting to produce multi-core
embedded platforms to meet these demands, purely single-core embedded
microkernels require an extension of their single-core primitives across
multiple cores.

In this paper, we presented \system, our design for extending a single-core
Hubris microkernel and its IPC semantics across multiple cores, by running the
microkernel as a multikernel, and implementing transparent cross-core IPC
mechanisms in kernel- and userspace.

Our evaluation demonstrates that single-core Hubris applications that meet our
requirements can benefit from the increased capacity and performance isolation
of two cores without any change to the application. A representative
smart, industrial IoT sensor can maintain a $1.75\times$ higher throughput
without sacrificing service quality when deployed across two cores compared to
a single-core deployment.

We have shown that \system can effectively enable a class of unchanged
single-core applications to take advantage of multiple cores.

\bibliographystyle{plain}
\bibliography{references.bib}

\appendix

% empty

\end{document}